\documentclass[aps,prb,reprint,superscriptaddress,amsmath,amssymb]{revtex4-2}

\usepackage[utf8]{inputenc}
\usepackage[T1]{fontenc}
\usepackage{graphicx}
\usepackage{xcolor}
\usepackage[
    colorlinks=true,
    linkcolor=blue,
    citecolor=blue,
    urlcolor=blue
]{hyperref}
\usepackage{natbib}

\begin{document}

\title{Development and Applications of a Cryogenic Noise Tunneling Microscope}

\author{B.A. Polyak}
\email{boriskatru@gmail.com}
\affiliation{Yu.A. Osipyan Institute of Solid State Physics, Russian Academy of Sciences, Chernogolovka, Moscow Region, Russia}
\affiliation{Moscow Institute of Physics and Technology, Dolgoprudny, Moscow Region, Russia}

\author{V.S. Khrapai}
\email{dick@issp.ac.ru}
\affiliation{Yu.A. Osipyan Institute of Solid State Physics, Russian Academy of Sciences, Chernogolovka, Moscow Region, Russia}

\begin{abstract}
A cryogenic noise tunneling microscope intended for local measurement of the shot noise of tunneling current with nanometer spatial resolution is presented. The instrument integrates scanning tunneling microscopy and spectroscopy, capacitance-based non-contact positioning, and radio-frequency noise measurement. We describe the architecture of the setup, the positioning and scanning protocols, and the calibration algorithm for the noise chain based on a calibration transistor, which makes it possible to account for the dependence of the noise gain on the equivalent load resistance, the intrinsic current noise of the cryogenic amplifier, and the background contribution of the room-temperature stage. Examples of measurement results on gold calibration structures and a high-$T_c$ single crystal are presented. The developed instrument paves the way for local noise spectroscopy of mesoscopic devices on partially insulating substrates at liquid $^4$He temperatures.
\end{abstract}


\maketitle

\section{Introduction}

The most common type of transport experiment consists in measuring the time-averaged response of a system to an external stationary perturbation. For example, when a harmonic voltage $V(t) = V_f \cos(2\pi f t)$ is applied to a conductor, the real part of the conductance at frequency $f$ can be extracted by current demodulation,
\begin{equation}
G(f) = \frac{2}{V_f\tau} \int_0^\tau I(t) \cos(2\pi f t)\,dt, \quad \tau \gg f^{-1}.
\label{eq:conductance}
\end{equation}
Such a procedure corresponds to time averaging and selects only a narrow frequency interval $\Delta f \sim \tau^{-1}$, which makes it possible to suppress broadband interference by increasing the averaging time $\tau$ and to avoid monochromatic pickup by detuning the measurement frequency~\cite{Kogan1996,Blanter2000}.
\begin{figure*}[t!]
\centering
\includegraphics[width=0.7\textwidth]{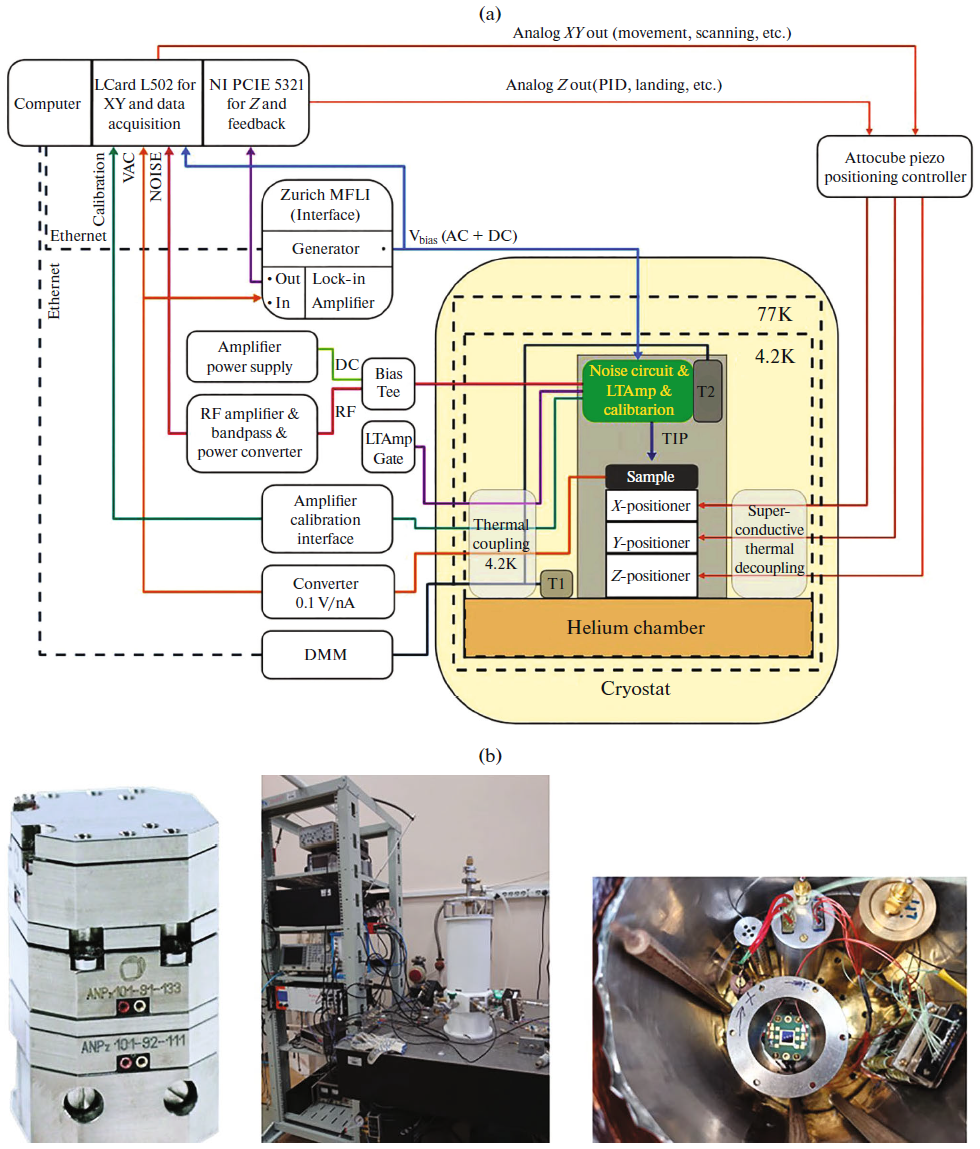}
\caption{Diagram of the device and its appearance. Overall architecture and key mechanical components of the cryogenic noise tunneling microscope. (a)~Schematic of the setup, including the cryostat, positioners, transport channel, and high-frequency noise chain. DMM stands for digital multimeter, which is used to read the resistance of thermometers T1 or T2. (b)~Photographs of the Attocube piezo-positioner stack, the assembled cryostat mounted on the optical table, and the sample space inside the cryostat. In the latter case, wiring thermalization stages for both the sample measurement and the piezo-positioner are visible, along with the RF-amplifier case and cryo-absorber.}
\label{fig:setup}
\end{figure*}

However, the time-averaged signal carries only part of the information about the system. Even at constant voltage, electric current exhibits spontaneous fluctuations $\delta I(t) \equiv I(t) - \langle I \rangle$. Such fluctuations may have very different origins: they may be associated with moving defects, slow environmental modes, and parasitic modulations, or they may arise from the discreteness of carrier charge and from fast microscopic scattering and relaxation processes~\cite{Kogan1996,Blanter2000,Piatrusha2018}. A natural characterization of such a random process is provided by the correlation function $\psi_I(t, t') = \langle \delta I(t)\delta I(t') \rangle$ and the noise spectral density $S_I(f)$, which is related to it by the Wiener--Khinchin theorem~\cite{Kogan1996,Blanter2000}. This is why noise measurements have long become an independent tool for studying mesoscopic transport.

Measurements of spontaneous current fluctuations are technically much more challenging than conventional transport measurements, because for a fixed bandwidth $\Delta f$ the signal-to-noise ratio can no longer be improved simply by increasing the averaging time. In particular, the measurement of shot noise arising from the discreteness of the elementary charge is nontrivial. The main property of the shot noise is the linear dependence of the noise spectral density on current, which can be expressed as
\begin{equation}
S_I = 2eFI,
\label{eq:shot_noise}
\end{equation}
where $F$ is the Fano factor and $e$ is the elementary charge. As W.~Schottky established long ago~\cite{Schottky1918}, in the case of independent electron transfer the shot noise is Poissonian with $F=1$. Pioneering studies in the early twentieth century demonstrated that noise measurements provide access both to charge-transfer statistics and to primary thermometry~\cite{Schottky1918,Hull1925,Johnson1925,Johnson1928}. Over the past decades, the study of shot noise in mesoscopic conductors has developed into a remarkably rich field. Among the most important results are noise suppression in quantum point contacts, measurement of fractional charge in the quantum Hall regime, experiments on fermionic quantum statistics, studies of non-equilibrium heat and charge transport, noise tomography of electron distributions, and local electron thermometry~\cite{Reznikov1995,Kumar1996,dePicciotto1997,Saminadayar1997,Henny1999,Oliver1999,Tikhonov2020,Denisov2021,Denisov2022,Baeva2021}. Some of these aspects are discussed in detail in the now-classic review by Blanter and B\"uttiker, as well as in later reviews~\cite{Blanter2000,Kobayashi2021,Piatrusha2018}.

A comparatively new direction in shot noise research is local noise spectroscopy, which goes beyond the spatially averaged noise response in a two-terminal configuration. In an early work in 1999, Gramespacher and B\"uttiker~\cite{Gramespacher1999} proposed a three-terminal noise measurement of a quantum conductor with an STM tip. They showed that such a measurement is sensitive to the local electronic energy distribution at the tip position. The possibility to extract the local energy distribution inside a metallic diffusive conductor, manifesting the non-equilibrium noise spectroscopy, has been demonstrated recently in lithographic tunnel junctions~\cite{Tikhonov2020}. Standard STM approaches are not intended for three-terminal studies, which is why recent progress in STM-based noise measurements still focuses on two-terminal shot noise of normal-superconductor tunnel junctions~\cite{Massee2018,Bastiaans2021}.

The goal of the present work is the creation and experimental validation of a cryogenic noise tunneling microscope, an instrument that combines the capabilities of scanning tunneling microscopy, tunneling spectroscopy, and capacitive positioning, and is therefore suitable for local shot-noise measurements in the spirit of the Gramespacher and B\"uttiker proposal~\cite{Gramespacher1999}. In contrast to a conventional STM, such an instrument makes it possible to characterize a given location on the surface of a mesoscopic conductor with both the transport and the noise response. The architecture of the setup, the calibration methods, and the results of its application are described below.

\begin{figure*}[t]
\centering
\includegraphics[width=0.95\textwidth]{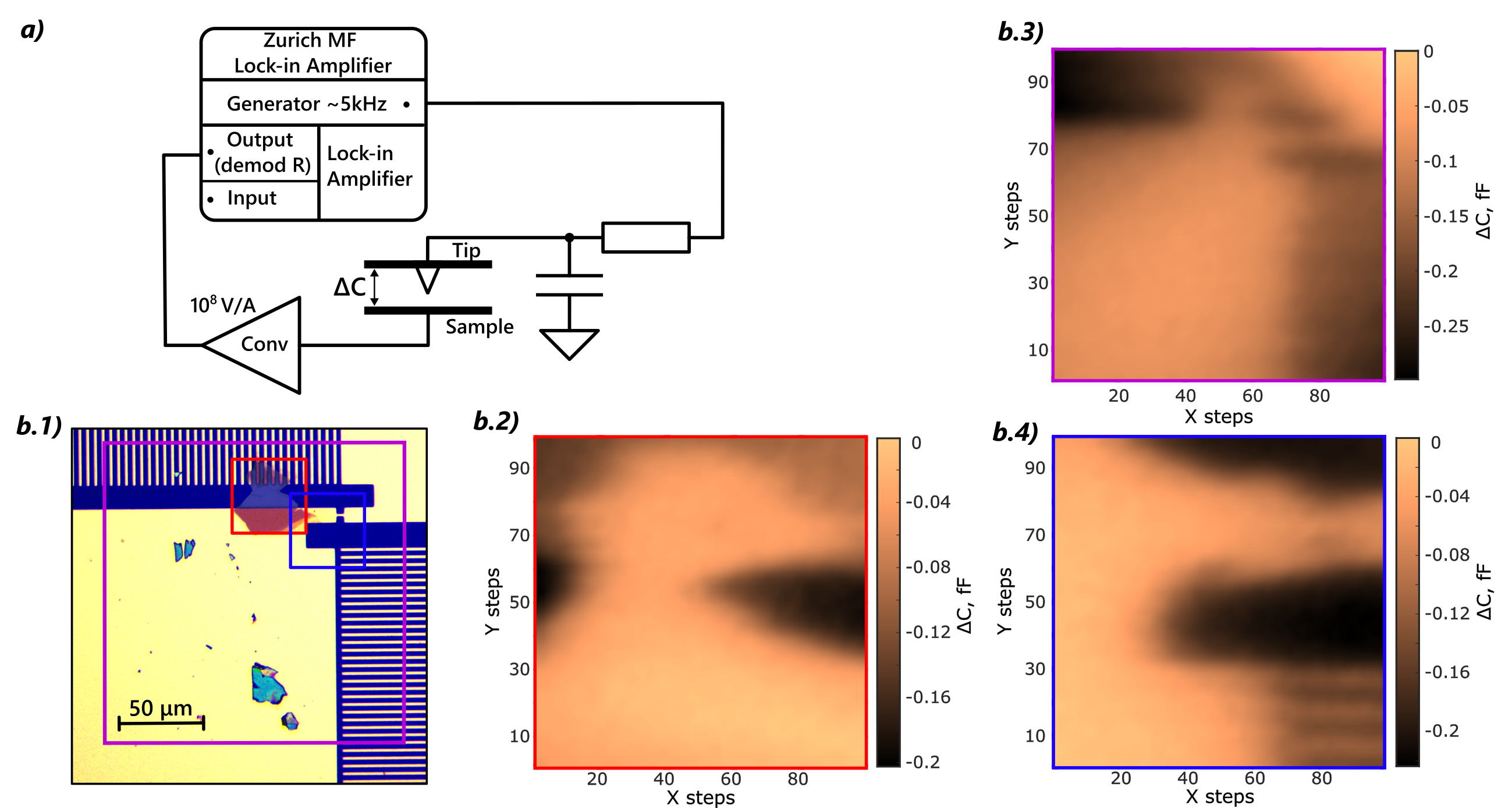}
\caption{Capacitance scan scheme and examples. (a)~Capacitive scanning measurement circuit; (b)~example of the capacitive scanning mode measurements with samples containing gold structures on an insulating substrate. Panel~(b.1) shows an optical image of a sample with a niobium diselenide flake ($\mathrm{NbSe_2}$), whose thickness could not be determined with STM because of the oxidized surface layer. Panels~(b.2), (b.3), and~(b.4) show capacitive measurements of different regions of the optical image, marked by the corresponding colors. The $\mathrm{NbSe_2}$ flake is most clearly visible in panel~(b.2).}
\label{fig:capacitance}
\end{figure*}

\section{Cryogenic Noise Tunneling Microscope}

The developed setup is an integrated hardware-software platform comprising a bath $^4$He cryostat, a three-axis stack of low-temperature Attocube piezo-positioners, an analog input/output system, a current converter (transimpedance amplifier), a high-frequency noise chain, and software for automated measurement control. The measurement part of the setup is located in the vacuum space of the cryostat and operates at a temperature of $4.2~\mathrm{K}$. In the chosen mechanical layout, the sample moves relative to a stationary tip, which simplifies the organization of positioning and the matching of the transport and noise channels. The overall architecture of the instrument is summarized in Fig.~\ref{fig:setup}(a).

\begin{figure*}[t]
\centering
\includegraphics[width=0.95\textwidth]{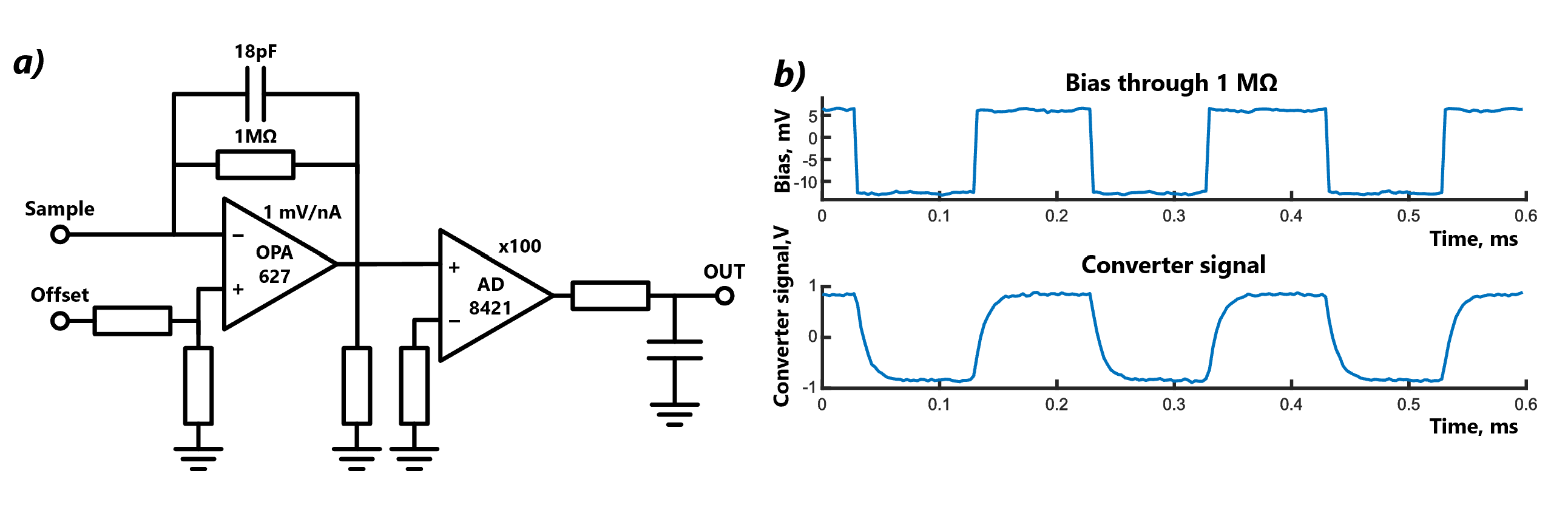}
\caption{Current-to-voltage converter and its transient response. (a)~Schematic of the current-to-voltage converter based on an operational amplifier followed by an instrumentation amplifier. The two-stage design provides low input impedance, high gain, and sufficient bandwidth for tunneling-current measurements. (b)~Representative test waveforms showing the applied input signal and the corresponding output response of the converter. The finite rise and fall times reflect the bandwidth limitation (about $20~\mathrm{kHz}$) of the first stage.}
\label{fig:converter}
\end{figure*}

The tunneling current is measured with a custom transimpedance amplifier based on an operational amplifier and an instrumentation amplifier. This two-stage design was chosen to combine low input impedance, sufficiently wide bandwidth, and high gain. In the implemented configuration, a bandwidth of about $20~\mathrm{kHz}$ was achieved at a gain of about $0.1~\mathrm{V/nA}$, which proved sufficient both for recording $I$--$V$ curves and for implementing fast height feedback. The current is measured from the sample side rather than from the tip side, because the tip side hosts the cryogenic noise preamplifier with appreciable input capacitance. A basic layout of the transimpedance amplifier and an example of a typical transient response are given in Fig.~\ref{fig:converter}(a) and Fig.~\ref{fig:converter}(b), respectively.

\begin{figure*}[t]
\centering
\includegraphics[width=0.95\textwidth]{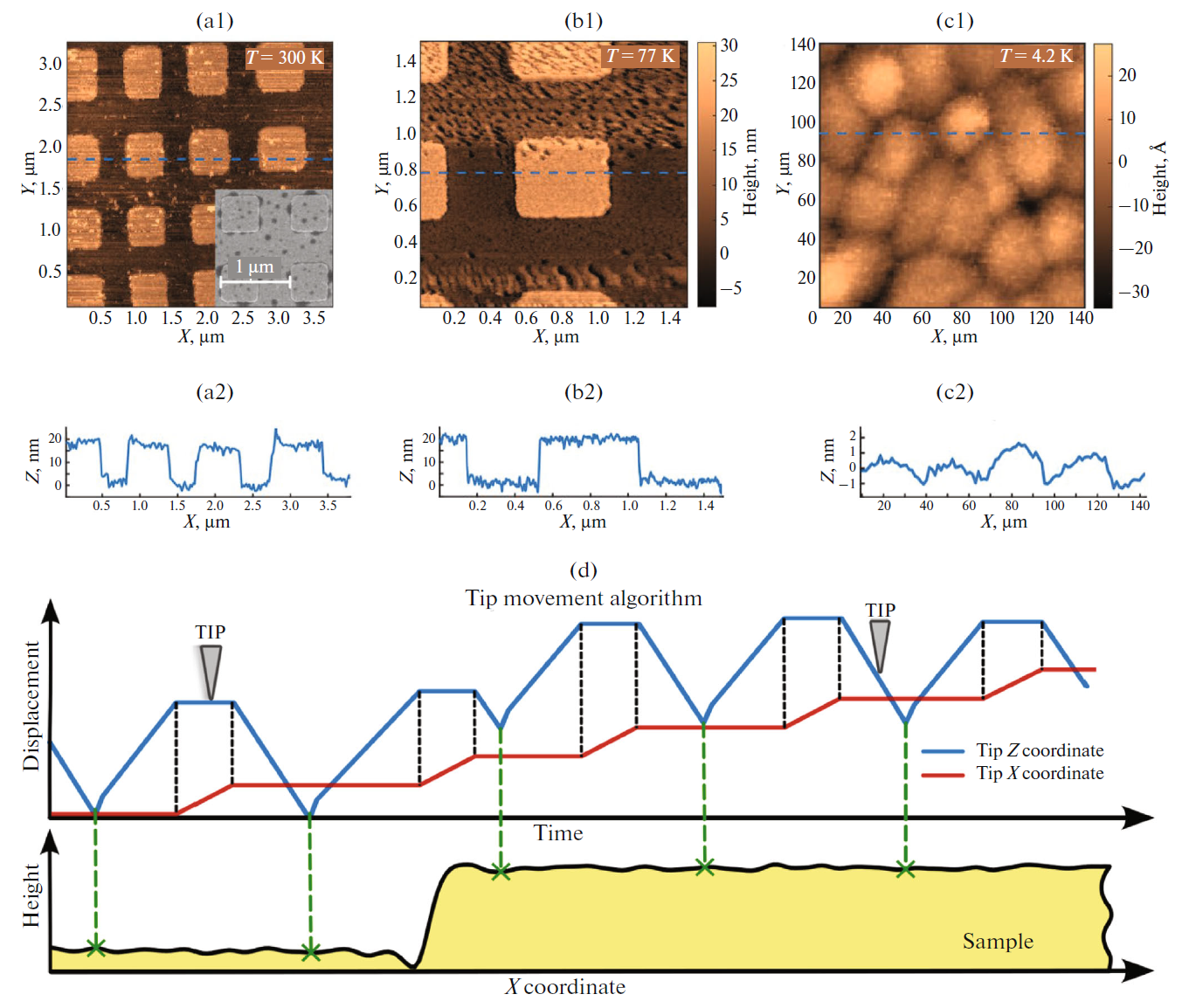}
\caption{Touch scan algorithm and example results. Examples of surface scans and line profiles obtained using the touch-scan technique: (a),~(b)~gold pillars at room temperature and liquid-nitrogen temperature, respectively; (c)~grains of Au thin film on a glass substrate measured at $4.2~\mathrm{K}$. (d)~Schematic illustration of the probe motion algorithm in touch scan mode as a function of time and lateral coordinate relative to the sample.}
\label{fig:touchscan}
\end{figure*}

The noise chain begins with a cryogenic $LC$ resonator. Its resonance frequency is $9.88~\mathrm{MHz}$, and the equivalent load resistance excluding the tunnel resistance is about $33~\mathrm{k\Omega}$. The cryogenic gain stage is built around an ATF-35143 HEMT transistor operating at $4.2~\mathrm{K}$ and a current of about $2\text{--}3~\mathrm{mA}$; the gain of this stage is approximately $1~\mathrm{dB}$. It is followed by room-temperature amplifiers with a total gain of about $75~\mathrm{dB}$, an $8\text{--}12~\mathrm{MHz}$ band-pass filter, and a diode power detector. This approach moves the most sensitive amplification stage into the cryogenic region and thereby reduces the contribution of noise from the subsequent stages. An important feature is the possibility of parallel measurement of conventional transport characteristics and the noise response of the same local tunnel junction. This is exactly what turns the setup into a tool for local noise spectroscopy rather than merely a combination of an STM and a standalone noise amplifier.

A separate engineering challenge was to ensure proper thermal anchoring of the setup elements under vacuum conditions. During optimization, the cryostat thermal insulation, the thermalization scheme for the wiring, and the placement of the amplification part of the noise chain were modified. At the current stage, a temperature of $4.2~\mathrm{K}$ has been achieved at both the sample and the cryogenic gain stage, and the cryostat maintains its operating regime for up to $26~\mathrm{h}$ using $1~\mathrm{liter}$ of liquid $^4$He. This substantially improved measurement reliability and the correctness of the noise calibration based on Johnson--Nyquist thermal noise. Thus, the instrument was brought to a state in which its main functions---scanning, $I$--$V$ measurements, capacitive positioning, and noise measurements---operate within a single reproducible thermal cycle. Photographs of the key mechanical components are collected in Fig.~\ref{fig:setup}(b). In the following we present the experimental results obtained with tungsten tips, electrochemically etched from a $0.3~\mathrm{mm}$ wire. The tip etching was performed in a $2~\mathrm{M}$ NaOH solution with the tip current measured continuously and interrupted with the Arduino controller in the spirit of Refs.~\cite{Ju2011,Chang2012}. A typical radius of the tip apex is about $10~\mathrm{nm}$.

\section{Positioning: Capacitive Scanning and Touch Scanning}

Working with real samples of complex geometry requires a reliable method for locating the desired conducting structure on a generally insulating substrate without risking damage to the tip. In such samples, the structures of interest may occupy only a certain fraction of the substrate area, so a direct search by tunneling scans is not feasible. For this reason, the setup first performs non-contact capacitive localization over a large area and only then brings the tip into tunneling proximity.

Large-range sample displacement is provided by a three-axis stack of low-temperature piezoelectric positioners. These positioners can operate either in an inertial slip-stick stepping mode, used for millimeter-scale motion during coarse positioning and large-area capacitive scans, or in a linear piezo-extension mode, used for fine local displacement. Thus, for primary orientation on the substrate, the stepping mode is combined with scanning capacitance microscopy (SCM), while the linear mode is used later for local approach, feedback, and topographic measurements.

In a typical regime, an AC voltage of about $5~\mathrm{V}$ at a frequency of about $5~\mathrm{kHz}$ is applied to the tip positioned $1~\mu\mathrm{m}\text{--}2~\mathrm{mm}$ above the surface. The displacement current caused by the capacitance between the tip and the sample is amplified by the same converter and then, after $R$-demodulation of the signal by a lock-in amplifier, is measured by the data acquisition board [see Figs.~\ref{fig:setup}(a) and \ref{fig:capacitance}(a)]. As a result, a map of the local capacitance is obtained that is sensitive to the geometry and electrical properties of the surface [see Fig.~\ref{fig:capacitance}(b)]. Conceptually, this approach goes back to scanning capacitance microscopy~\cite{Matey1985}, which in the present work is integrated into a unified positioning cycle.

Experimentally, the developed capacitive mode allows rapid identification of micrometer-scale structures and brings the tip into the desired sector of the sample without lengthy tunneling scans over large areas. As shown in Fig.~\ref{fig:capacitance}(b.4), features about $2~\mu\mathrm{m}$ wide could be reliably distinguished with the tip positioned about $1~\mu\mathrm{m}$ above the sample. An important advantage is the large working scale: depending on the tip height and scan parameters, one can survey areas much larger than the typical size of a tunneling scan. The capacitive scanning area using this technique can reach $20~\mathrm{mm}^2$ with a typical scanning time of $2$ to $30~\mathrm{min}$ depending on the scanning area and resolution. The method proved especially useful on gold structures, samples with flakes of conducting van der Waals materials [see Fig.~\ref{fig:capacitance}(b.3) for a $\mathrm{NbSe_2}$ flake], and other devices where blind tunneling positioning is not possible. A representative example of step-by-step non-contact localization using capacitive scans is shown in Fig.~\ref{fig:capacitance}.

After selecting the desired conducting region, the probe tip is brought into proximity, a procedure referred to as ``landing''. The automatic landing algorithm along the $z$ axis is based on the steps of a piezoelectric positioner interrupted by linear translation with simultaneous detection of the onset of tunneling current. The landing process is interrupted upon detection of a selectable critical current. In this regime, high-speed signal readout and control along the $z$ axis are critically important, because they determine the safety of the approach. Implementation on a fast input/output board [NI PCIe 5321, see Fig.~\ref{fig:setup}(a)] reduced the feedback response time to below $20~\mu\mathrm{s}$ and enabled reliable automatic approach suitable for cryogenic operation.

Once landing is complete, topographic measurements are enabled. We developed a touch-scanning mode based on the same principle depicted in Fig.~\ref{fig:touchscan}(d). At each point, the tip is lowered until a preset tunneling-current threshold is reached. The current and the corresponding height ($Z$ signal), used as the topographic signal, are recorded; the tip is then retracted to a selectable height and moved to the next $XY$ coordinate. The main advantage of this mode is the simplicity and speed of adjustment for different samples: it does not require fine tuning to the specifics of the surface to obtain a high-quality scan and substantially reduces the risk of damaging the tip even when working on samples with large height variations in non-optimal regimes [see Figs.~\ref{fig:touchscan}(a) and \ref{fig:touchscan}(b)]. A typical $100\times 100$-point scan with the tip retracted by about $40~\mathrm{nm}$ after each probing event takes only $1\text{--}2~\mathrm{min}$ or less. The data of Figs.~\ref{fig:touchscan}(a) and \ref{fig:touchscan}(b) demonstrate the possibility of topographical measurement of a test Au structure with artificial surface roughness exceeding $10~\mathrm{nm}$. The lateral resolution of the instrument is at the nanometer scale, which is more than enough to resolve the typical grain size of various thermally evaporated metal films [see Figs.~\ref{fig:touchscan}(c.1) and \ref{fig:touchscan}(c.2)]. The instrument is not intended to achieve atomic resolution, which is an important engineering trade-off determined by the application goal of the instrument.

\section{Transport and Noise Spectroscopy at a Selected Point}

\begin{figure*}[t]
\centering
\includegraphics[width=0.95\textwidth]{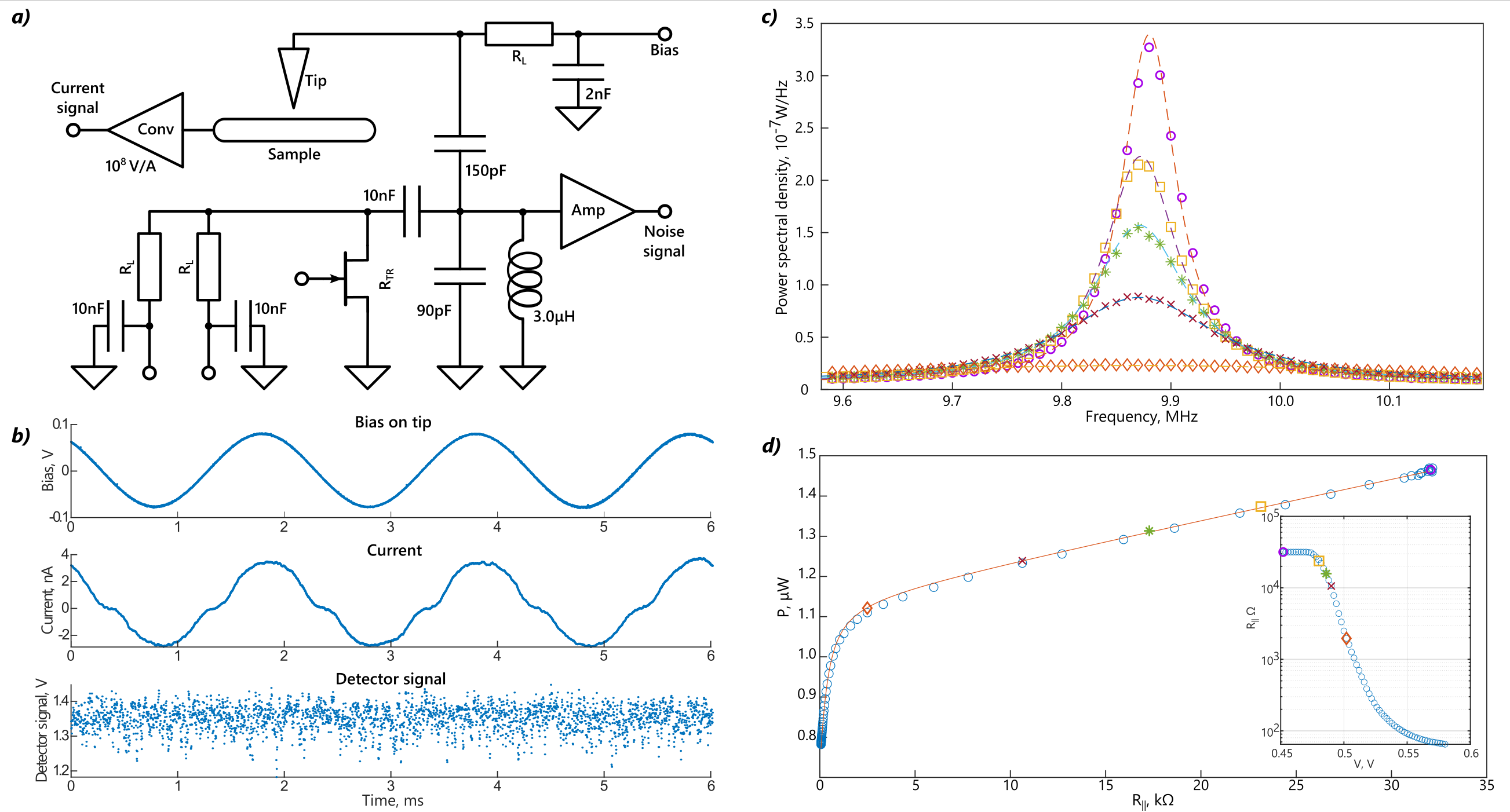}
\caption{Calibration of the high-frequency noise chain. (a)~Schematic of the resonant circuit of the noise amplifier with the calibration transistor. (b)~Example of synchronously recorded time traces during a sinusoidal voltage sweep: tip bias, tunneling current, and diode-detector signal. The detector signal is most noisy and requires long-term averaging to resolve the shot noise. (c)~Measured (colored markers) and calculated (orange dotted line) resonance curves of the noise amplifier for different resistances of the calibration transistor. (d)~Output power of the diode detector as a function of the equivalent load resistance. The output power equals the mean-squared voltage fluctuation divided by the 50\,$\mathrm{\Omega}$ input resistance of the diode detector. The colored markers indicate the points corresponding to the resonance curves shown in panel~(c). The inset shows the dependence of the total load resistance on the gate voltage of the calibration transistor.}
\label{fig:calibration}
\end{figure*}

After capacitive localization, tip landing, and topographic inspection, a particular point on the sample is selected for transport and noise measurement. During the measurement, the setup records three synchronized quantities: the tip bias $V(t)$, the tunneling current $I(t)$, and the output signal of the high-frequency noise detector $N(t)$ [see Fig.~\ref{fig:calibration}(b)]. The mean tunnel-junction transparency is stabilized by active height feedback, while the voltage is swept continuously and repeatedly over the chosen bias interval.

The height feedback is based on a modified PI controller. In this loop, the error signal is the deviation of the $R$ component of the demodulated tunneling-current signal at the MFLI lock-in output from its setpoint, while the control signal is the voltage applied to the piezo element, which changes the tip-sample distance almost linearly. The difficulty is that the tunneling current itself depends sharply on distance; in dimensionless form, after calibration constants are absorbed, this dependence can be written as $I \sim U \exp(-z)/z$, where $z$ is the tip height~\cite{Simmons1963,Tersoff1983}. As a result, the same proportional and integral gains cannot be used for widely different tunneling-current setpoints if the error signal is taken proportional to the deviation of current from target. To overcome this difficulty, the measured current is transformed into a ``linearized'' height coordinate before it is used by the controller. The inverse transformation is written as $z = W(Ux)$, where $W$ is the Lambert $W$ function and $x$ is proportional to the inverse measured current. After this transformation, both the control signal and the error signal are approximately proportional to the tip height, which enables uniform regulation over a wide range of tunneling currents.

For spectroscopy, a sinusoidal voltage sweep is applied to the tip at a frequency of $f \approx m \times 111.111~\mathrm{Hz}$, where $m$ is an integer in the range $1\text{--}6$. The current, noise, and bias channels are recorded synchronously over many sweep cycles. The raw data are stored in binary form for each channel in separate $2~\mathrm{s}$-long series (referred to as subseries below). The data acquisition board (LCard L-502) samples the signal at $2~\mathrm{MHz}$, which with the three active channels gives an effective sampling rate $f_s = 2~\mathrm{MHz}/3 \approx 666.666~\mathrm{kHz}$ per channel. The sweep frequency is thus chosen such that the number of samples per period, $L = f_s/f = 6000/m$, is an integer. This acquisition regime makes it possible to record up to about $10^3$ individual noise $I$--$V$ traces per second and obtain high-quality shot-noise signals on a time scale of $\sim 10^3~\mathrm{s}$. The final current and noise characteristics are obtained by averaging over hundreds of thousands to millions of periods, with the processing algorithm explained below.

\section{Data Processing Method}

The processing algorithm converts the continuous synchronized records into current-voltage and noise-voltage dependencies. The integer number of samples per sweep period allows complete periods to be identified within each subseries without sample-rounding phase error; incomplete edge fragments are discarded. Each period is then divided into two monotonic half-cycles corresponding to the forward and backward voltage sweeps. The voltage minimum and maximum, determined from the averaged period, define the sweep phase. The backward branch is reversed along the voltage axis so that both branches are represented as functions of increasing $V$.

The next step is channel synchronization and reduction of each extracted half-cycle to a fixed voltage representation. To compensate for the finite response time of the electronics, the current ($I$) and noise ($N$) channels are shifted by calibrated integer numbers of samples relative to the voltage channel:
\begin{equation}
I_{\mathrm{corr}}[n] = I[n + \Delta_I], \qquad N_{\mathrm{corr}}[n] = N[n + \Delta_N].
\label{eq:sync_shift}
\end{equation}
Each corrected half-period is then reduced to a fixed number of voltage points by block averaging of $V$, $I$, and $N$. This suppresses high-frequency random fluctuations while preserving the measured voltage values of the sinusoidal sweep.

Trace rejection is required because the transparency of the tunnel junction remains sensitive to drift, vibrations, and microscopic changes in the barrier even when the feedback is active. Averaging is physically meaningful only for groups of sweeps with similar $I$--$V$ shapes; otherwise, both the transport curve and the extracted noise characteristic can be distorted. The first rejection stage is therefore performed independently within each subseries and separately for the forward and backward branches. A preliminary in-subseries average is calculated, and every individual half-cycle is compared with it after interpolation to the reference voltage points. The quality metric is
\begin{equation}
D_{j,s}^{\alpha} = \frac{1}{M} \sum_{k=1}^{M} \left( I_{j,s}^{\alpha}(V_k) - \bar{I}_{s}^{\alpha}(V_k) \right)^2,
\label{eq:quality_metric}
\end{equation}
where $s$ labels the subseries, $j$ labels the half-cycle, $\alpha \in \{\mathrm{FW}, \mathrm{BW}\}$ denotes the sweep direction, and $M$ is the number of points in the processed curve. Half-cycles with $D_{j,s}^{\alpha} > D_{\mathrm{crit1}}$ are rejected. This removes sweeps affected by transient mechanical disturbances, short changes of the tip-sample distance, electrical interference, or tunneling instabilities; the subseries averages are then recalculated from the accepted half-cycles only.

The second rejection stage is applied to the complete measurement (all subseries). After the first stage, each subseries produces one averaged forward and one averaged backward characteristic. These curves are projected onto a common voltage grid by linear interpolation, a global reference curve is calculated, and unsuccessful subseries are rejected using the same mean-square metric with a stricter threshold $D_{\mathrm{crit2}} < D_{\mathrm{crit1}}$. The final output consists of two averaged and filtered characteristics, $\mathrm{VANC}_{\mathrm{FW}} = \{V, I, N\}_{\mathrm{FW}}$ and $\mathrm{VANC}_{\mathrm{BW}} = \{V, I, N\}_{\mathrm{BW}}$, each containing $V$, $I$, and $N$. Their agreement is used as an additional quality criterion for junction stability and correct channel synchronization before the data are used for further quantitative noise analysis.

\section{Calibration of the Noise Chain}

The power at the output of the diode detector comes not only from the shot noise of the tunnel junction itself, but also from the Johnson--Nyquist thermal noise of the load resistors, the input current noise of the cryogenic amplifier, and the noise of the room-temperature stage. In addition, the gain of the chain depends on the equivalent load resistance $R_\parallel$, which includes both the resistance of the resonant circuit and the (differential) resistance of the tunnel junction itself. It is important to characterize the load dependence of the gain in the case of strongly nonlinear $I$--$V$ curves, as, e.g., for tunnel spectroscopy of superconducting devices.
\begin{figure*}[t]
\centering
\includegraphics[width=0.7\textwidth]{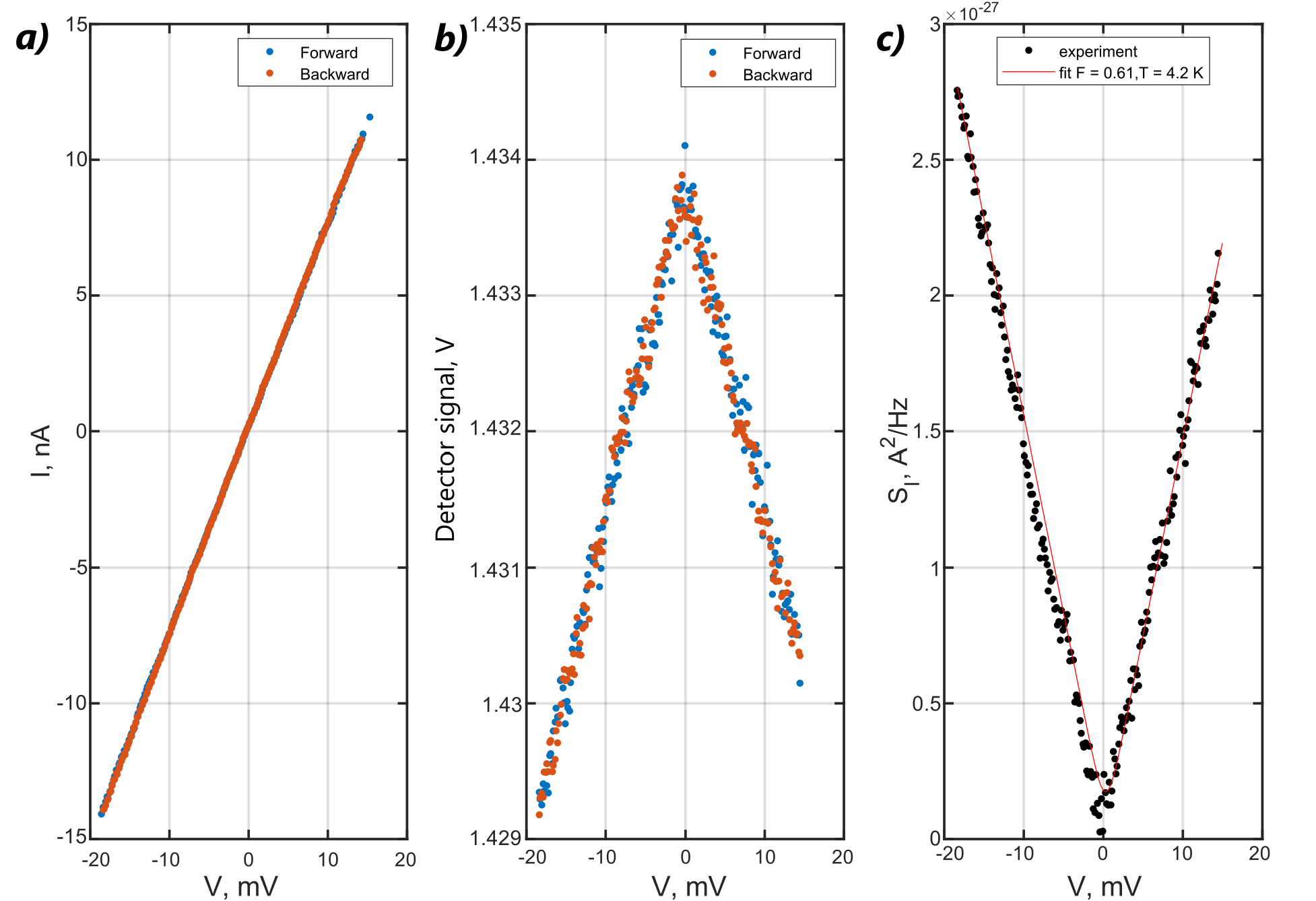}
\caption{Example measurements on gold sample. (a)~$I$--$V$ characteristics of tunnel contact; (b)~raw power detector signal (averaged for $\sim 1000~\mathrm{s}$); (c)~processed shot noise signal after calibration and its fit with $F = 0.61$.}
\label{fig:gold}
\end{figure*}

Our calibration scheme is based on an integrated calibration transistor, similar to previous studies~\cite{Tikhonov2014,Shpagina2026}; see the schematics of Fig.~\ref{fig:calibration}(a). We use a commercial accumulation-mode ATF-55143 transistor, with the channel resistance $R_{\mathrm{tr}}$ tunable by the gate voltage in the range from $40~\Omega$ to virtually infinite at cryogenic temperatures. In the frequency range of interest, the total input impedance of the cryogenic amplifier equals
\begin{equation}
Z^{-1}(\omega, R_\parallel) = \frac{1}{R_\parallel} + \frac{1}{i\omega L} + i\omega C_p,
\label{eq:impedance}
\end{equation}
where $L$ is the resonator inductance, $C_p$ is the total parallel capacitance of the circuit including the capacitance of a coaxial cable, and $R_\parallel$ is the total resistive load seen by the resonator. During calibration, $R_\parallel$ is controlled by changing $R_{\mathrm{tr}}$, as seen from the schematics of Fig.~\ref{fig:calibration}(a). The total current-noise source at the input of the tank circuit produces a voltage-noise spectral density of
\begin{equation}
S_V(\omega) = \left( S_{I}^\mathrm{JN}(R_\parallel) + S_{I}^\mathrm{Amp} + S_{I}^\mathrm{tip} \right) |Z(\omega, R_\parallel)|^2.
\label{eq:sv_omega}
\end{equation}
Here $S_{I}^\mathrm{JN}(R_\parallel) = 4k_B T / R_\parallel$ is the Johnson--Nyquist current noise of the equivalent load at the calibration temperature $T$, $S_{I}^\mathrm{Amp}$ is the input current-noise spectral density of the cryogenic amplifier, and $S_{I}^\mathrm{tip}$ is the non-equilibrium current-noise contribution of the tunnel junction, which is absent during calibration with a retracted tip.

After amplification and band-pass filtering, the diode detector measures the frequency-integrated noise power (mean-squared voltage fluctuation):
\begin{equation}
P_{\mathrm{diode}} = P_{\mathrm{bg}} + G_0^2 \int_0^\infty |F(\omega)|^2 S_V(\omega) \frac{d\omega}{2\pi},
\label{eq:p_diode_int}
\end{equation}
where $G_0$ is the voltage gain of the amplification chain, $F(\omega)$ is the voltage transfer function dominated by the band-pass filter at the input of the diode detector, and $P_{\mathrm{bg}}$ is the additive detector background. This background includes the detector offset and the noise contribution of the cryogenic amplifier and room-temperature amplification stage not affected by the impedance of the tank circuit.

It is convenient to combine all frequency-dependent factors into the integral current-noise gain
\begin{equation}
G(R_\parallel) = G_0^2 \int_0^\infty |F(\omega)|^2 |Z(\omega, R_\parallel)|^2 \frac{d\omega}{2\pi}.
\label{eq:gain_int}
\end{equation}
With this definition, the detector signal can be written as
\begin{equation}
P_{\mathrm{diode}}(R_\parallel) = P_{\mathrm{bg}} + G(R_\parallel) \left( \frac{4k_B T}{R_\parallel} + S_{I}^\mathrm{Amp} + S_{I}^\mathrm{tip} \right).
\label{eq:calibration}
\end{equation}
This equation is the basis of the calibration procedure. The present setup is calibrated at a single known temperature, close to the helium bath temperature ($4.2~\mathrm{K}$). The possibility to vary $R_\parallel$ in a wide range from tens of ohms to tens of kiloohms [inset of Fig.~\ref{fig:calibration}(d)] with the calibration transistor allows one to determine both $P_{\mathrm{bg}}$ and $S_{I}^\mathrm{Amp}$. The background $P_{\mathrm{bg}}$ is determined from the linear extrapolation of $P_{\mathrm{diode}}(R_\parallel)$ toward $R_\parallel = 0$, which works well for $R_\parallel < 200~\Omega$, when the resonance width exceeds the frequency range of the band-pass filter. The amplifier current noise $S_{I}^\mathrm{Amp}$ is determined from the linear slope of $P_{\mathrm{diode}}(R_\parallel)$ with $R_\parallel$ on the high-resistance end, where the resonance width is small compared to the frequency range of the band-pass filter and the gain dependence on $R_\parallel$ is linear with an offset. The frequency-dependent noise spectral density measured with the spectrum analyzer is shown in Fig.~\ref{fig:calibration}(c) by symbols together with the theoretical fits (dashed lines). The measured dependence of $P_{\mathrm{diode}}(R_\parallel)$ is shown in Fig.~\ref{fig:calibration}(d). In this case the fixed load of the cryogenic tank circuit consisted of three thin metal-film resistors $R_L = 100~\mathrm{k\Omega}$; the complete shape of $P_{\mathrm{diode}}(R_\parallel)$ therefore determines both $G(R_\parallel)$ and $S_{I}^\mathrm{Amp}$ and allows one to extract the shot noise of the tunnel current even in a nonlinear transport regime using Eq.~\eqref{eq:calibration}.
\begin{figure*}[t]
\centering
\includegraphics[width=0.7\textwidth]{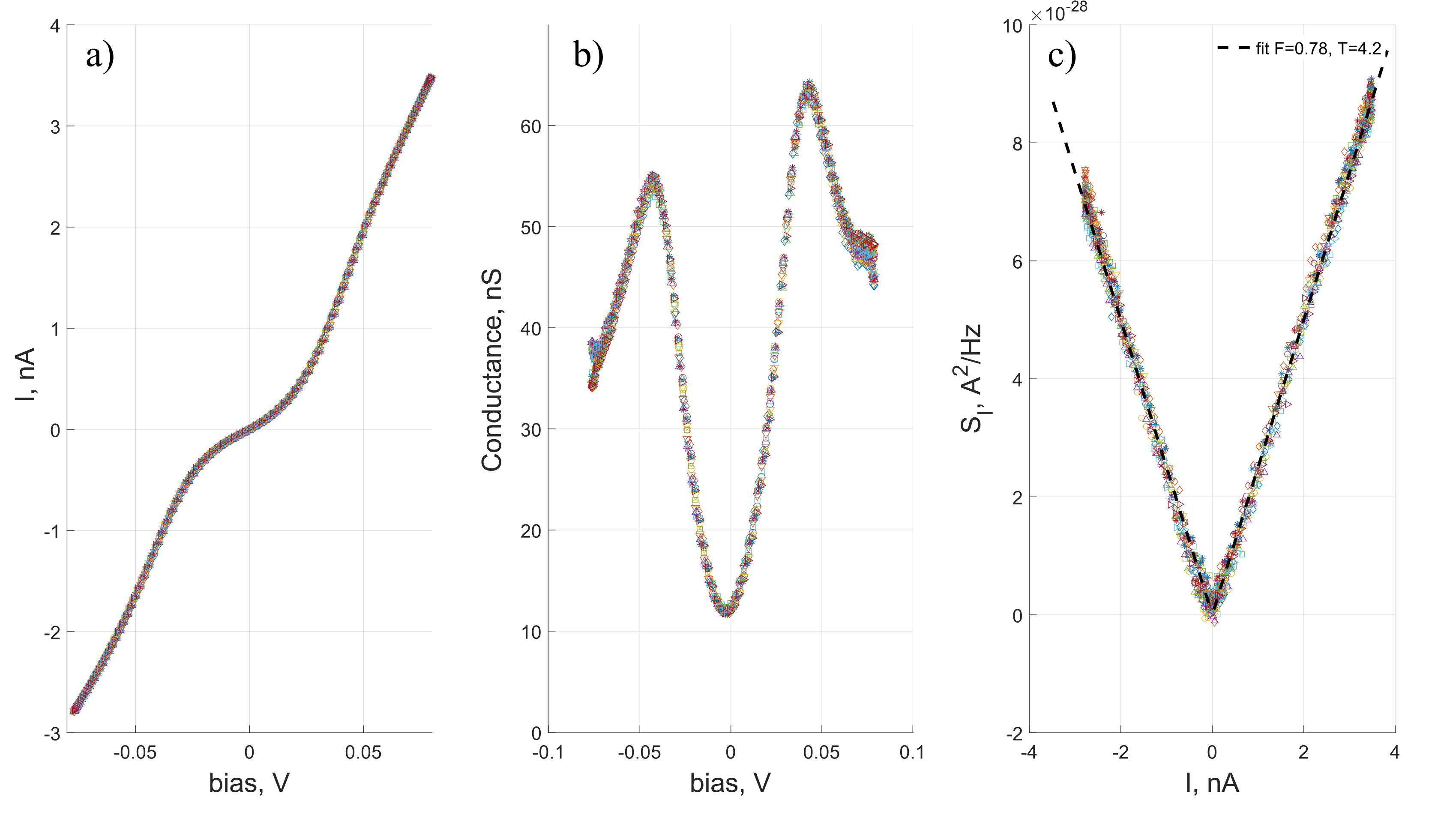}
\caption{Example measurements on $\mathrm{Bi_2Sr_2CaCu_2O_{8+\delta}}$ sample. (a)~$I$--$V$ characteristics in 6 different experimental series, $1000~\mathrm{s}$ for each one; (b)~differential conductance for each characteristic in the series; (c)~processed shot noise signal after calibration and its fit with $F = 0.78$.}
\label{fig:bscco}
\end{figure*}

\section{Measurement Results}

The transport and noise performance of the setup was verified on Au calibration structures and on a high-$T_c$ substrate. Figure~\ref{fig:gold} shows the bias voltage dependence of the tunnel current, detector signal, and the calibrated shot noise on an Au film at $4.2~\mathrm{K}$. The voltage range is chosen low enough to stay in the linear response regime. The measurement contains forward and backward characteristics averaged for approximately $1000~\mathrm{s}$, and the calibrated shot-noise signal (averaged between the two sweep directions). The linear dependence $S_I(V)$ clearly demonstrates the shot-noise behavior; however, the obtained Fano factor $F = 0.61$ is considerably sub-Poissonian.

The performance of the setup beyond the linear response regime is tested on a superconducting high-$T_c$ single crystal $\mathrm{Bi_2Sr_2CaCu_2O_{8+\delta}}$ ($T_c = 91~\mathrm{K}$). The device was cleaved right before the cooldown and exposed to air for no longer than a few minutes. Figure~\ref{fig:bscco}(a) shows high-quality $I$--$V$ curves obtained over a single $\sim 1.5~\mathrm{h}$-long run. The complete dataset was divided into six consecutive traces, each acquired during approximately $1000~\mathrm{s}$, and the result for each such trace is shown with separate symbols. Similarly, the calibrated shot noise data shown in Fig.~\ref{fig:bscco}(b) was obtained. 
The calibrated noise is fitted with an effective Fano factor $F = 0.78$, again somewhat below the Poissonian value ($F = 1$). Note that in spite of the strongly nonlinear $I$--$V$ shape, which comes from the gap in the density of states, the shot noise dependence is still linear, without any indication of gap-related features. This is not surprising for the $d$-wave symmetry of the order parameter in $\mathrm{Bi_2Sr_2CaCu_2O_{8+\delta}}$, which results in a dominant contribution of single-particle tunneling over Andreev reflection at sub-gap energies.

On the technical side, the data of Figs.~\ref{fig:gold} and \ref{fig:bscco} demonstrate the capabilities of the instrument in local transport and noise spectroscopy at the nanometer scale. On the physical side, the reduced values of the Fano factor are surprising for tunnel junctions with resistances in the $1$ to a few $10~\mathrm{M\Omega}$ range. We attribute this reduction to the effect of contamination at the tip apex, which results in a double-tunnel-junction (DTJ) behavior. For such a DTJ one may expect $0.5 < F < 1$, depending on the transparency ratio~\cite{Blanter2000}. Note, however, that the exact value of the Fano factor is not important for local noise spectroscopy as long as the tunnel transport remains elastic~\cite{Tikhonov2020}. The fact that the shot noise dependence remains linear up to voltages on the order of $100~\mathrm{mV}$ in Fig.~\ref{fig:bscco}(b) clearly shows that inelastic processes are absent.

\section{Conclusion}

We developed and tested a cryogenic noise tunneling microscope combining scanning tunneling microscopy, tunneling spectroscopy, capacitive positioning, and radio-frequency noise measurements in a single instrument at $4.2~\mathrm{K}$. We developed protocols for capacitive search of a structure on a partially insulating substrate with micrometer-scale spatial resolution, tip landing, capacitive and touch scanning, and full calibration of the noise chain. Measurements on gold structures and high-$T_c$ single crystals show that the setup is suitable for future use in local noise spectroscopy on a variety of micro- and nano-structured devices.

\begin{acknowledgments}
We are grateful to S.~U.~Piatrusha for his invaluable contributions at the early stage of this work. We also thank E.~S.~Tikhonov and A.~I.~Kolbatova for their insights and discussions; S.~Y.~Vassilyev for technical help with the cryostat thermal insulation; E.~V.~Shpagina for help with technical drawing; and A.~D.~Shovkun for help with electrochemical etching.

\end{acknowledgments}


%

\end{document}